\documentclass[man, 12pt, floatsintext, biblatex]{apa7}

\usepackage{csquotes}
\usepackage{amsmath,amsthm}
\usepackage[T1]{fontenc}
\usepackage{newtxtext,newtxmath}
\hypersetup{hidelinks}
\allowdisplaybreaks

\newtheorem{proposition}{Proposition}
\newtheorem{corollary}{Corollary}
\newtheorem{assumption}{Assumption}
\theoremstyle{remark}
\newtheorem{remark}{Remark}

\newcommand{\pool}{\mathcal{I}}
\newcommand{\Anc}{\mathcal{A}}
\newcommand{\Lau}{\mathcal{L}}
\newcommand{\obs}{\mathrm{obs}}
\newcommand{\dd}{\,\mathrm{d}}
\newcommand{\E}{\mathbb{E}}
\newcommand{\Var}{\mathrm{Var}}
\newcommand{\plim}{\operatorname*{plim}}
\newcommand{\rhoA}{\rho_{\Anc}}
\newcommand{\wlau}{w_{\Lau}}
\newcommand{\normal}{\mathcal{N}}

\title{Preventing Calibration Bias From Item Launches Under Population Change}
\shorttitle{Item Launches Under Population Change}
\authorsnames{Paul A. Jewsbury, Manqian Liao, Marco S. Chen, Steven W. Nydick}
\authorsaffiliations{Duolingo}

\abstract{In continuous testing programs, items are launched and retired throughout the year while the proficiency distribution changes with test date. We show that this combination can bias item calibration even when the item response model is correctly specified. The missing data created by a launch are missing at random given test date but non-ignorable for calibration models that omit it. A launched item's difficulty is biased by the unmodeled population shift times one minus the anchor reliability, and over repeated launches the bias accumulates until population change appears entirely as item parameter drift. Allowing the latent distribution to differ across time blocks bounded by launches removes the bias. Simulations, including one based on an operational score trajectory, support these results.}

\keywords{item calibration, missing data, continuous testing, multiple-group item response theory, online calibration}

\authornote{
The authors thank Alina von Davier for comments on an earlier draft.

Correspondence concerning this article should be addressed to Paul A. Jewsbury, Duolingo, Inc., 141 S St Clair St, Pittsburgh, PA 15206, United States. Email: paul.jewsbury@duolingo.com}

\begin{document}

\maketitle

Large-scale digital assessments increasingly test continuously: examinees sit for the assessment on demand, year-round, rather than on a small number of fixed administration dates \parencite{settles2020,naismith2026}. Testing continuously also requires maintaining the item pool continuously. New items are written, screened, calibrated, and launched into operational use \parencite{wainermislevy2000}; compromised or aging items are retired; and selection algorithms and exposure controls are adjusted.

Changes to the item pool matter for calibration because they determine which responses are missing. Whether an item could have been administered to an examinee depends on the date of the test session, and test date is related to proficiency. School calendars produce within-year growth and summer loss \parencite{cooper1996,kuhfeld2021seasonal}, admissions deadlines concentrate stronger or weaker applicants in particular months, and the composition of the examinee population changes over time \parencite{longford2015equating,naismith2026}. Seasonal patterns in scores have been documented in frequently administered tests \parencite{leehaberman2013,leevondavier2013,lee2021harmonic} and are anticipated in quality-assurance systems for continuously administered tests \parencite{liaoetal2022}, and in continuously administered credentialing programs whose candidates test soon after completing an educational program, the ability distribution shifts seasonally, and items calibrated on data from early in the cycle had markedly less accurate parameter estimates \parencite{wyse2016seasonality}. Large disruptions can also shift achievement within a single year: COVID-19 school closures, for example, were projected to produce substantial learning losses \parencite{kuhfeldetal2020}. Item exposure is therefore related to proficiency, and the missing data created by a launch are non-ignorable for any calibration model that does not condition on test date. In equating terms, calibration across a launch is a common-item nonequivalent-groups design \parencite{kolenbrennan2014,hansonbeguin2002}, regardless of whether it is analyzed as one, and the validity of such designs rests on assumptions about data that are missing by design \parencite{holland2008missing,sinharay2010neatmissing,sanmartin2022neat}. Equating itself can be framed as a missing-data problem: even with a correct IRT model and adequate linking, the ability distribution is not nonparametrically identified, so neither is the equating solution, although the resulting uncertainty is small at realistic test lengths and wrongly assuming normality can introduce bias \parencite{bolsinova2016equating}.

Launch-induced missingness differs from the missingness produced by adaptive item selection. Because adaptive selection depends only on observed responses, the resulting missingness is ignorable for likelihood-based and Bayesian inference that uses each examinee's complete observed response vector \parencite{mislevywu1996,mislevychang2000,glas2000,eggenverhelst2011,jewsburyluvanrijn2024}. Ignorability is lost, however, when the analysis omits information on which selection depended, such as earlier responses or routing stages \parencite{jewsburyvanrijn2020,wang2020subscale,liu2025catmissing}. Missingness due to a launch depends instead on test date, a variable outside the response process that is correlated with proficiency. Conditioning on the observed responses therefore does not make the mechanism ignorable: test date must be included in the calibration model for the missingness to be ignorable \parencite{jewsburyluvanrijn2024}. Launch-induced missingness also differs from nonignorable item nonresponse, such as omitted and not-reached items, which depends on unobserved quantities such as the missing responses or latent response propensities correlated with proficiency \parencite{zheng2026nonignorable,guo2026omitted}.

The contribution of this paper is to show that changes in item availability over time, combined with changes in the proficiency distribution, can produce systematic calibration bias even when the item response model itself is correctly specified. The bias arises because the population model used in calibration omits the variable on which item availability depends; it requires neither misfit of the item response functions, nor item parameter drift, nor small samples. The bias from any single launch is proportional to the unmodeled population shift and is often small. Because each launched cohort is calibrated against anchors that carry the bias of earlier launches, however, the bias accumulates over repeated launches. In the limit, changes in the population mean are absorbed entirely into the item parameters, and reported scores no longer reflect them.

The missing-data theory needed here is well established. Likelihood-based and Bayesian inference may ignore a missingness mechanism when the missing data are missing at random and the parameters of the mechanism are distinct from those of the analysis model \parencite{rubin1976,littlerubin2019,seaman2013}. The most directly relevant result concerns covariate-dependent missingness \parencite{little1995}. A mechanism that depends only on fully observed covariates is ignorable for models that condition on those covariates but not for models that marginalize over them. \textcite{mislevysheehan1989} established the corresponding role of collateral information about examinees in item parameter estimation, and mishandling missing values in conditioning-model covariates can bias population estimates \parencite{grund2021missing}. For incomplete calibration designs, \textcite{eggenverhelst2011} showed that marginal maximum likelihood (MML) requires the ability distribution of each design group to be correctly specified; this requirement is the closest antecedent to the present problem. In adaptive designs, the analogous requirement is that the calibration model include the responses on which routing depended \parencite{jewsburyvanrijn2020}, and this extends to a broad class of adaptive designs \parencite{jewsburyvanrijn2025}. Targeted calibration designs apply the group-specific requirement deliberately: booklets are assigned according to an ability-related covariate such as school grade, and the calibration estimates a separate latent distribution for each group \parencite{eggenverhelst2011,berger2019targeted}. A launch creates the same structure unintentionally, with calendar time as the covariate. Its practical relevance was shown by \textcite{demars2002incomplete}: calibrating incomplete data from groups of different ability under a single population model overestimated the difficulties of items on the easier form, taken by the lower-ability group, and underestimated those on the harder form. Equating bias likewise grows with the size of the group difference \parencite{powers2014groupdifferences}.

Two frameworks allow the latent distribution to depend on examinee characteristics, and both estimate item and population parameters by marginal maximum likelihood \parencite{bockaitkin1981}. In multiple-group IRT, each of a set of discrete groups has its own latent mean and variance \parencite{bockzimowski1997}. In latent regression IRT, the latent mean is a linear function of covariates with a common residual variance \parencite{mislevy1991,mislevybeaton1992,vondavier2006,vondavier2010stochastic}. The multiple-group model is thus a latent regression on group indicators with group-specific residual variances, and moderated nonlinear factor analysis extends latent regression by letting the variance and the item parameters also depend on covariates \parencite{bauer2017mnlfa}. Several procedures that go by other names are applications of the multiple-group model. Concurrent calibration in the common-item nonequivalent-groups design is multiple-group estimation with groups defined by administration, and it is usually compared with separate calibration followed by linking \parencite{hansonbeguin2002,kim2007criterion}; for many groups with differential item functioning, see \textcite{robitzsch2022mean}. International assessments fit the same model with groups defined by cycle \parencite{martin2019timss} or by country and cycle \parencite{vondavier2019pisa} and then fit a latent regression to generate plausible values \parencite{vondavier2019population,jewsburyjiagonzalez2024}. A separate distinction, which applies to both frameworks, is whether anchor item parameters are estimated jointly with the new items or fixed at earlier estimates. Multiple-group fixed item parameter calibration, for example, is the multiple-group model with the anchors fixed \parencite{kim2019multigroupfpc}. In either framework, the normal distribution assumed for each group or for the residual can be replaced by a more flexible form \parencite{mislevy1984,woods2006spline,casabianca2015loglinear,paganin2023semiparametric,li2026kernel}, and its fit can be tested \parencite{monroe2021latent}. A more flexible shape reduces the bias from a misspecified distribution but does not address the present problem, because the missingness depends on time, and a single distribution of any shape does not condition on time. For the present problem, the question is not which framework to use or what shape to assume, but which variables the population model conditions on. In continuous testing, the relevant variable, the calendar time of the session, has not usually been included as a grouping variable or a covariate.

Research on online calibration has focused on estimation, linking, and design \parencite{stocking1988,ban2001,vanderlindenren2015,renetal2017,chen2017online,kang2020online,vanderlinden2020shadow,yuanetal2023,he2026online,yuan2026online}. In calibration more generally, item parameters predicted from item features have been used as informative priors to reduce sample size requirements \parencite{ulitzsch2026predictions}. Fixed item parameter calibration is widely used operationally \parencite{kim2006}, including in PISA, where the fixed trend-item parameters anchor the scale on which country-specific latent distributions are estimated, and the estimated country means and standard deviations depend on the values to which those items are fixed \parencite{konig2021fipc}. Studies of fixed item parameter calibration have shown that the latent distribution must be updated when the calibration sample differs from the reference population \parencite{kim2006,keller2013sustainability}. Over longer horizons, error can accumulate over chains of equatings \parencite{guo2010,puhan2008scaledrift}, and under item parameter drift the choice between chain and joint linking affects the accuracy of longitudinal trend estimates \parencite{engels2025linking}. Item parameter drift and change in the latent trait both affect scale stability \parencite{babcock2012rasch}, and drift also distorts the measurement of individual change \parencite{cooperman2025amc}. Methods have therefore been developed to monitor items over time for parameter drift and compromise \parencite{guo2017drift,lee2021cusum,chen2022itempool,vanderlinden2022compromise,du2025changepoint,lim2026drift}. The specification of the population model over the pretest window has received less attention. When launches are not modeled explicitly, two specifications are common: a single population held fixed over the program's history, or a separate population estimated for each calibration window. Neither conditions on time at the launches. The first misspecifies the population whenever it has changed since the reference distribution was set, and the second does so whenever a launch occurs within a window. We study an alternative in which the latent distribution may differ across time blocks whose boundaries coincide with launches.

The next section establishes when launch-induced missingness is ignorable, derives the bias of unconditioned calibration for a single launch and over repeated launches, and describes the cost of conditioning on time. We then evaluate these results in a controlled simulation and in a simulation in which true proficiencies follow the trajectory observed in the Duolingo English Test.

\section{Theory}

\subsection{Setup and Notation}

Persons $j = 1, \dots, N$ take the test at calendar times $t_j \in [0, T]$. Person $j$'s proficiency $\theta_j$ depends on arrival time through
\begin{equation}\label{eq:population}
\theta_j \mid t_j \sim \normal\!\left(\mu(t_j),\, \sigma^2(t_j)\right),
\end{equation}
where $\mu(\cdot)$ and $\sigma(\cdot)$ are unknown functions of calendar time. We assume normality for ease of exposition. The item pool is $\pool$, and item $i \in \pool$ is available for administration during a window $\mathcal{W}_i \subseteq [0, T]$ whose endpoints are set by the item's launch and retirement. Responses follow a two-parameter logistic model,
\begin{equation}\label{eq:2pl}
\Pr(y_{ij} = 1 \mid \theta_j; \xi_i) = \operatorname{logit}^{-1}\!\left(a_i (\theta_j - b_i)\right), \qquad \xi_i = (a_i, b_i),
\end{equation}
with conditional independence across items given $\theta_j$. Let $M_{ij} \in \{0, 1\}$ indicate that item $i$ was administered to person $j$, let $m_j = (M_{ij})_{i \in \pool}$, and let $y_{\obs,j}$ denote person $j$'s observed responses.

The administration design selects items from the available set, possibly adaptively and with randomized exposure control. We assume throughout that selection depends on the responses only through the observed history and time:
\begin{equation}\label{eq:selection}
\Pr(m_j \mid y_j, t_j; \phi) = \Pr(m_j \mid y_{\obs,j}, t_j; \phi),
\end{equation}
where $\phi$ parameterizes the selection rule. Condition \eqref{eq:selection} covers fixed forms, randomized seeding of new items, and computerized adaptive selection with exposure control \parencite{kingsburyzara1989,sharpnacketal2026}. For adaptive selection it is understood sequentially, with each selection depending only on responses already observed \parencite{mislevywu1996}. The condition also makes the dependence of selection on $t_j$ explicit. Because an item cannot be administered outside $\mathcal{W}_i$, any launch or retirement inside a calibration window makes missingness depend on $t_j$.

A calibration pools sessions from a window $\mathcal{T} = [\tau_0, \tau_1]$. We compare two classes of analysis models. In the \emph{unconditioned} model, $\theta \sim \normal(\mu_0, \sigma_0^2)$ for all sessions in $\mathcal{T}$, with $(\mu_0, \sigma_0)$ either fixed for identification or estimated. In the \emph{conditioned} model, the latent distribution depends on time, either through blocks $g(t) \in \{1, \dots, G\}$ that partition $\mathcal{T}$, with $\theta \mid t \sim \normal(\mu_{g(t)}, \sigma^2_{g(t)})$, or through a latent regression $\theta_j = \beta' f(t_j) + \varepsilon_j$ with basis $f$ and $\varepsilon_j \sim \normal(0, \sigma^2_\varepsilon)$. Previously calibrated items $\Anc$ (\emph{anchors}) may have parameters fixed at their operational values, while newly launched items $\Lau$ are calibrated. Estimation is by marginal maximum likelihood \parencite{bockaitkin1981} or Bayesian inference \parencite{nydickliaolockwood2026}.

\subsection{Ignorability}

\begin{proposition}[Ignorability given time]\label{prop:ignorable}
Suppose selection satisfies \eqref{eq:selection} and $\phi$ is distinct from the item parameters $\xi$ and the population parameters $\eta$. Then for any analysis model that conditions on arrival time, that is, any model specifying $f(y_{\obs,j} \mid t_j; \xi, \eta)$, including the time-blocked and latent regression models above, the missing-data mechanism is ignorable: direct-likelihood and Bayesian inference for $(\xi, \eta)$ based on $\prod_j f(y_{\obs,j} \mid t_j; \xi, \eta)$, ignoring the selection mechanism, is valid.
\end{proposition}

\begin{proposition}[Marginal non-ignorability]\label{prop:nonignorable}
Suppose (i) the availability or selection probability of at least one item changes at an interior time of the calibration window $\mathcal{T}$ (a launch, retirement, or algorithm change), and (ii) $\mu(\cdot)$ or $\sigma(\cdot)$ is non-constant on $\mathcal{T}$, so that the distribution of $\theta$ differs between the periods before and after the change. Then for the unconditioned analysis model $f(y_{\obs}; \xi, \eta)$, which omits $t$, the mechanism is not missing at random: $\Pr(m_j \mid y_j)$ depends on the missing responses.
\end{proposition}

Proposition~\ref{prop:ignorable} follows from the standard factorization argument. For Proposition~\ref{prop:nonignorable}, marginalizing the mechanism over arrival time gives
\begin{equation}\label{eq:marginalmech}
\Pr(m_j \mid y_j) \;=\; \int \Pr(m_j \mid y_{\obs,j}, t)\, p(t \mid y_j) \dd t .
\end{equation}
Under condition (ii), the posterior $p(t \mid y_j)$ depends on the missing responses, because each response is informative about $\theta$ and $\theta$ is associated with $t$. Under condition (i), the selection probability varies with $t$. The integral in \eqref{eq:marginalmech} therefore varies with $y_{\mathrm{mis},j}$, and the marginal model does not satisfy missingness at random. Both proofs are given in the Appendix.

\subsection{Bias of Unconditioned Calibration}

The results in this subsection are exact for a linear-factor auxiliary model. The controlled simulation evaluates them as approximations for the logistic model \eqref{eq:2pl}. Proofs, regularity conditions, and the extension to within-window variation in the population mean are given in the Appendix. We first consider a single launch.

\medskip
\noindent\textbf{Setting L (single launch).} Anchors $\Anc$ have correctly calibrated, fixed parameters with total information $I_\Anc$. Let $v = I_\Anc^{-1}$ denote the error variance of the anchor-based ability estimate and $\rhoA = 1/(1 + v) \in [0, 1)$ its reliability under the assumed population. The unconditioned model takes $\theta \sim \normal(0, 1)$. A launched item $n \in \Lau$ is observed only during an exposure window in which $\theta \sim \normal(\delta, 1)$, where $\delta$ is the exposure-weighted mean of $\theta$ relative to the mean implied by the unconditioned model. When the historical population assumption is retained, $\delta$ is the full shift since the previous calibration. When a single population is estimated on a window that spans the launch, $\delta$ is the difference between the mean during the item's exposure period and the window average. The derivations use the linear-factor model $y_{ij} = a_i(\theta_j - b_i) + e_{ij}$ with $e_{ij} \sim \normal(0, 1)$, under which the anchor score $x = \theta + \varepsilon$, $\varepsilon \sim \normal(0, v)$, is sufficient for $\theta$. For the logistic model we use the marginal anchor reliability under the assumed population as $\rhoA$.

\begin{proposition}[Bias under a single launch]\label{prop:bias}
Under Setting L, the unconditioned pseudo-true parameters \parencite{white1982} of the launched item are, exactly in the linear-factor model,
\begin{equation}\label{eq:biasb}
\plim \hat{a}_n = a_n , \qquad \plim \hat{b}_n = b_n - (1 - \rhoA)\,\delta .
\end{equation}
Thus, when the population mean during the item's exposure exceeds that of the model by $\delta$, the item's difficulty is underestimated by $(1 - \rhoA)\delta$ and its discrimination is unbiased. The result reflects the general fact that, in marginal estimation, the metric of the item parameters is set by the assumed latent distribution \parencite{bockaitkin1981}, although whether the prior or the posterior ability distribution defines that metric can matter in practice \parencite{kim2026calibration}: the anchors pull the launched item toward the operational metric, and the remainder of the shift is absorbed into its difficulty. If examinees are subsequently scored by maximum likelihood using the full pool, and launched items contribute a fraction $\wlau$ of test information, the score bias is
\begin{equation}\label{eq:biastheta}
\E\!\left[\hat{\theta} - \theta\right] \;=\; -\,\wlau\,(1 - \rhoA)\,\delta ,
\end{equation}
exactly in the linear-factor model and to first order under Bayesian scoring and the logistic model.
\end{proposition}

\begin{corollary}[Direction and attenuation]\label{cor:heuristics}
Under Setting L: (i) the magnitude of the score bias is bounded by $|\delta|$, and the bound is approached only as $\rhoA \to 0$ and $\wlau \to 1$, so the score bias can at most offset the population shift; (ii) the bias decreases in the anchor reliability and vanishes as $\rhoA \to 1$; and (iii) the bias is proportional to the launched items' share of test information.
\end{corollary}

In practice, the anchors were themselves calibrated at earlier launches, so their bias is passed on to the next cohort. To study repeated launches, represent the pool as $K = 1/\pi$ slots of equal information. Each calibration cycle $g = 1, \dots, G$ retires the oldest slot and launches a new one, so each cohort remains in the pool for $K$ cycles. As in operational practice, parameters of previously calibrated items are fixed. The population mean changes by $\delta$ per cycle while the assumed population remains $\normal(0, 1)$. Setting L applies within each cycle, with each launched slot calibrated against the $K - 1$ retained slots as anchors.

\begin{proposition}[Accumulation of bias]\label{prop:accumulation}
In the linear-factor model, the difficulty bias $B_g$ (defined so that positive values indicate items that appear too easy) of the cohort launched at cycle $g$ satisfies
\begin{equation}\label{eq:recursion}
B_g = (1 - \rhoA)\, g\delta + \rhoA\, \bar{B}^{\Anc}_g ,
\end{equation}
where $\bar{B}^{\Anc}_g$ is the mean bias of the $K - 1$ anchor slots at cycle $g$, and the score bias at cycle $g$ is $S_g = -K^{-1} \sum_{k = g-K+1}^{g} B_k$, with $B_k = 0$ for the original, unbiased cohorts. Moreover,
\begin{equation}\label{eq:steady}
B_g = g\delta - \frac{\rhoA K \delta}{2 (1 - \rhoA)} + O(\lambda^g), \qquad S_g - S_{g-1} \;\to\; -\delta ,
\end{equation}
where $\lambda < 1$ is the largest modulus among the roots of $z^{K-1} = \tfrac{\rhoA}{K-1} \sum_{j=0}^{K-2} z^j$ (in particular, $\lambda = \rhoA$ when $K = 2$). In the steady state, reported scores drift by $-\delta$ per cycle relative to the true values, which exactly offsets the change in the population mean, for any anchor reliability and refresh rate.
\end{proposition}

Equation~\eqref{eq:steady} decomposes the bias path into a steady-state component and a transient component. In the steady state, the mean reported score remains constant while the population mean continues to change, and the population trend appears instead as drift in the item parameters. The anchor reliability and the refresh rate do not affect this rate. They determine the constant in \eqref{eq:steady}, a lag of $\rhoA K \delta / \{2(1 - \rhoA)\}$ between a cohort's bias and the cumulative shift $g\delta$, and the rate at which the transient component decays. During the first $K - 1$ cycles, the unbiased original cohorts remain among the anchors, so the first launched cohort is biased by only $(1 - \rhoA)\delta$ (Proposition~\ref{prop:bias}) and the scale drifts by less than $\delta$ per cycle. After the original cohorts are retired, no items link the scale to its original metric, and the remaining deviation from the steady-state path decays geometrically at rate $\lambda$. With $K = 2$ and $\rhoA = .9$, for example, the deviation halves approximately every seven cycles.

The following example shows how a bias too small to detect at a single launch becomes large through accumulation. Consider quarterly calibration cycles, a pool that turns over annually ($K = 4$), anchor reliability $\rhoA = .80$, and a population mean that rises by $0.025$ standard deviations per quarter ($0.1$ per year). At the first launch, the launched cohort's difficulty bias is $0.2 \times 0.025 = 0.005$ and the score bias is about $-0.001$, far smaller than the standard error of a typical calibration. Applying the recursion \eqref{eq:recursion}, after three years (12 cycles) the population mean has risen by $0.30$ but the score bias is $-0.13$, so reported scores show less than 60\% of the true change. After five years, the score bias is $-0.29$ against a true change of $0.50$, and the shortfall continues to grow toward the steady state in which reported scores do not change at all. With $\rhoA = .90$, the score biases are $-0.07$ and $-0.18$, smaller but still large relative to the annual change.

\subsection{Conditioning on Time}

\begin{assumption}[Anchor invariance]\label{ass:anchor}
The parameters of previously calibrated items are constant over the calibration window.
\end{assumption}

Assumption~\ref{ass:anchor} is needed to distinguish population change from item change, which cannot be separated without invariance assumptions or design features \parencite{goldstein1983,kolenbrennan2014,baldwinetal2025}; population invariance of equating functions is examined by \textcite{dorans2000invariance} and \textcite{moses2008invariance}. Drift in the anchor parameters is confounded with population change, as in any nonequivalent-groups design, and must be monitored separately \parencite{guo2017drift}, for example by applying anchor-free methods for detecting differential item functioning across time blocks \parencite{wang2022dif}.

Under Assumption~\ref{ass:anchor}, the time-blocked estimator maximizes
\begin{equation}\label{eq:mgml}
L\!\left(\xi_{\Lau}, \{\mu_g, \sigma_g\}_{g=1}^{G}\right) = \prod_{j=1}^{N} \int \prod_{i:\, M_{ij} = 1} \Pr(y_{ij} \mid \theta; \xi_i)\; \frac{1}{\sigma_{g(t_j)}}\,\varphi\!\left(\frac{\theta - \mu_{g(t_j)}}{\sigma_{g(t_j)}}\right) \dd\theta ,
\end{equation}
with anchor parameters fixed, launched-item parameters free, and one mean and variance per block \parencite{bockzimowski1997,kim2019multigroupfpc}. By Proposition~\ref{prop:ignorable}, inference based on \eqref{eq:mgml} may ignore the selection mechanism provided that block boundaries are placed at every launch. We focus on the time-blocked model because its block boundaries can be aligned with launches directly. The latent regression alternative is considered in the Discussion.

Because the anchor parameters are fixed, the two-block model is equivalent to a simpler procedure. If the launched items are administered only after the launch, the pre-launch factor of the likelihood shares no parameters with the launched items. The two-block model fit to the full window and a single-group model fit to the post-launch data then yield identical estimates of the launched-item parameters and of the post-launch latent distribution. The latter procedure is fixed item parameter calibration with an updated latent distribution \parencite{kim2006,keller2013sustainability,kim2019multigroupfpc}. Programs that use this procedure therefore already condition on time once per window. The remaining question is where to place block boundaries when a window contains a launch.

\begin{remark}[Variance cost and a decision rule]\label{rem:cost}
Conditioning adds two parameters per block. In the linear-factor model, the information about a block mean is $\rhoA$ per examinee, because each anchor score has variance $\sigma^2 + v = 1/\rhoA$ at $\sigma = 1$; hence $\Var(\hat{\mu}_g) \approx 1/(\rhoA n_g)$. Error in the estimated block mean affects a launched item's difficulty with the same coefficient as an unmodeled shift: the conditioned estimator has $\hat{b}_n = b_n + (1 - \rhoA)(\hat{\mu}_g - \mu_g) + \cdots$, which adds variance $(1 - \rhoA)^2 / (\rhoA n_g)$. Comparing this with the squared bias $(1 - \rhoA)^2 \delta^2$ of the unconditioned estimator, the factors $(1 - \rhoA)^2$ cancel, so conditioning has smaller mean squared error when
\begin{equation}\label{eq:rule}
|\delta| \;>\; \left(\rhoA\, n_g\right)^{-1/2},
\end{equation}
that is, when the anticipated shift exceeds the standard error of the block mean.
\end{remark}

\section{Controlled Simulation}

\subsection{Design}

The simulation study used linear (nonadaptive) forms in order to focus on the missing-data mechanism and to evaluate Propositions~\ref{prop:bias} and~\ref{prop:accumulation} quantitatively. It was implemented in R with fixed random seeds, with 500 replications per cell. Each replication simulated $G = 8$ calibration cycles. The pool held $J \in \{12, 48\}$ items, all of which were administered to every examinee in a cycle. Each cycle retired the $r = \pi J$ oldest items and launched $r$ new ones, with true parameters $a_i \sim U(0.8, 1.3)$ and $b_i \sim \normal(0, 1)$ and refresh fraction $\pi \in \{.25, .50\}$, so that each cohort remained in the pool for $K \in \{4, 2\}$ cycles. The operational parameters of the initial pool were set to their true values. The population followed one of four paths: no change; linear drift of $\delta \in \{0.125, 0.25\}$ per cycle; or a seasonal path $\mu_g = 0.25 \sin(2\pi g / 8)$. Samples of $N_g \in \{500, 2{,}000\}$ examinees were drawn in each cycle. Realized final-cycle marginal anchor reliabilities ranged from $.53$ ($J = 12$, $\pi = .50$) to $.87$ ($J = 48$, $\pi = .25$).

\subsection{Calibration Approaches and Outcomes}

Under every approach, only the launched items were calibrated. Anchor parameters were fixed at their current \emph{operational} estimates, which places each cycle on the operational scale through fixed item parameter calibration \parencite{kim2006,robitzsch2025}. Estimation error and bias therefore propagate across cycles. The approaches differed only in the data window and the population model. Four approaches were compared: (a) \emph{fixed-prior unconditioned}, which used the cycle's data with $\theta \sim \normal(0,1)$ held fixed, as in Proposition~\ref{prop:accumulation}; (b) \emph{pooled unconditioned}, which estimated a single population over a window combining the current and previous cycles, with data on the launched items available only from the current cycle; (c) \emph{conditioned}, which used the cycle's data with its population estimated and, by the equivalence described above, corresponds to the two-block model on the pooled window; and (d) \emph{oracle}, which used the true parameters.

The primary outcome was the bias of the estimated population mean in each cycle. After each cycle's calibration, we fixed the parameters of all items in the pool at the values produced by the approach and fit a single-group model to that cycle's responses by MML, estimating the mean and standard deviation of the latent distribution. Its bias relative to the true mean $\mu_g$ measures the systematic error that the approach introduces into reported scores. Because the parameter bias in Proposition~\ref{prop:bias} shifts all scores by approximately the same amount, this estimate quantifies the systematic bias in individual scores without the finite-test bias or shrinkage of individual estimates. Parameter biases for the launched items are also reported. Theoretical predictions were computed from the recursion \eqref{eq:recursion} using each cell's realized marginal anchor reliability $\rho_{\Anc,g}$, with the prediction for approach (c) equal to zero. For approach (a), $g\delta$ in \eqref{eq:recursion} was replaced by the cycle's population mean $\mu_g$, which equals $g\delta$ under linear drift. For approach (b), the estimated window population absorbs the anchors' accumulated bias, so the anchor term enters with weight one, and the unmodeled shift is no longer the cumulative shift but the difference between the population mean during the launched items' exposure (the current cycle) and the window average, $\mu_g - (\mu_{g-1} + \mu_g)/2 = (\mu_g - \mu_{g-1})/2$. The recursion for approach (b) is therefore
\begin{equation}\label{eq:recursionpooled}
B_g = \bar{B}^{\Anc}_g + (1 - \rho_{\Anc,g})\,\frac{\mu_g - \mu_{g-1}}{2} , \qquad g \ge 2 ,
\end{equation}
with $B_1 = \bar{B}^{\Anc}_1 = 0$ because the window at $g = 1$ contains a single cycle. Under linear drift, each launched cohort's difficulty bias thus exceeds the mean bias of its anchors by $(1 - \rhoA)\delta/2$, the reduced pooled-window rate, rather than lagging the full cumulative shift $g\delta$ as under approach (a). The score bias is $S_g = -K^{-1} \sum_{k = g-K+1}^{g} B_k$ under both approaches.

\subsection{Results}

Figure~\ref{fig:study1} shows bias trajectories for $N_g = 2{,}000$ and $\pi = .25$, and Table~S1 in the Supplementary Material reports final-cycle observed and predicted bias and root mean squared error (RMSE) for every cell. For the fixed-prior approach, the recursion closely approximated the observed trajectories under moderate drift. Final-cycle bias was $-0.502$ (predicted $-0.492$) for $J = 12$ and $K = 4$, and $-0.802$ (predicted $-0.796$) for $K = 2$. Under the seasonal path the prediction was nearly exact ($0.042$ observed and predicted for $J = 12$), including the nonzero bias at cycle~8, when the population mean had returned to zero.

Under the steeper drift condition the observed bias exceeded the prediction ($-1.06$ vs.\ $-0.98$ for $\delta = 0.25$ and $J = 12$). A likely explanation is that the prediction uses the anchor reliability under the assumed population. As the population moves beyond the anchors' difficulty range, the anchors provide less information at the population's location, the effective reliability decreases, and a larger share of the shift is reflected in the launched items. The discrimination estimates showed a related pattern. Consistent with \eqref{eq:biasb}, in the fixed-prior cells with $N_g = 2{,}000$ the mean ratio of estimated to true discrimination for launched cohorts was within $1.2\%$ of one on the null and seasonal paths. The ratio increased with the cumulative shift, however, exceeding one by $6\%$ to $16\%$ across cells once the population had moved two standard deviations, which indicates that the linear-factor approximation becomes less accurate at large shifts.

The pooled approach accumulated bias much more slowly than the fixed-prior approach, with final-cycle bias one seventh to one quarter as large under drift ($-0.083$ observed vs.\ $-0.071$ predicted for $K = 4$; $-0.197$ vs.\ $-0.190$ for $K = 2$; $0.029$ vs.\ $0.028$ on the seasonal path), but under drift its bias continued to grow over all eight cycles. Conditioning reduced the absolute bias to at most $0.03$ in every cell with $N_g = 2{,}000$. With $N_g = 500$, a residual bias of up to $-0.12$ remained in the cells with the steepest drift. Because this residual decreased with sample size, it is more plausibly attributable to finite-sample estimation error propagating through sequentially fixed anchors than to the missing-data mechanism. Treating anchor estimates as known is itself an approximation that ignores their sampling error \parencite{jewsburynydick2026}.

Conditioning increased RMSE under the null path, as anticipated by Remark~\ref{rem:cost}. The final-cycle RMSE of the estimated mean was $0.052$ for the conditioned approach and $0.034$ for the fixed-prior approach with $J = 12$, $\pi = .25$, and $N_g = 2{,}000$, and $0.161$ and $0.063$, respectively, in the cell with the largest difference ($N_g = 500$, $\pi = .50$). Under drift of $0.125$ per cycle the ordering reversed, and the differences were an order of magnitude larger ($0.075$ vs.\ $0.504$ and $0.233$ vs.\ $0.808$ in the corresponding cells).

\begin{figure}[htbp]
\caption{Bias of the Estimated Population Mean by Calibration Cycle}
\label{fig:study1}
\centering
\includegraphics[width=0.78\textwidth]{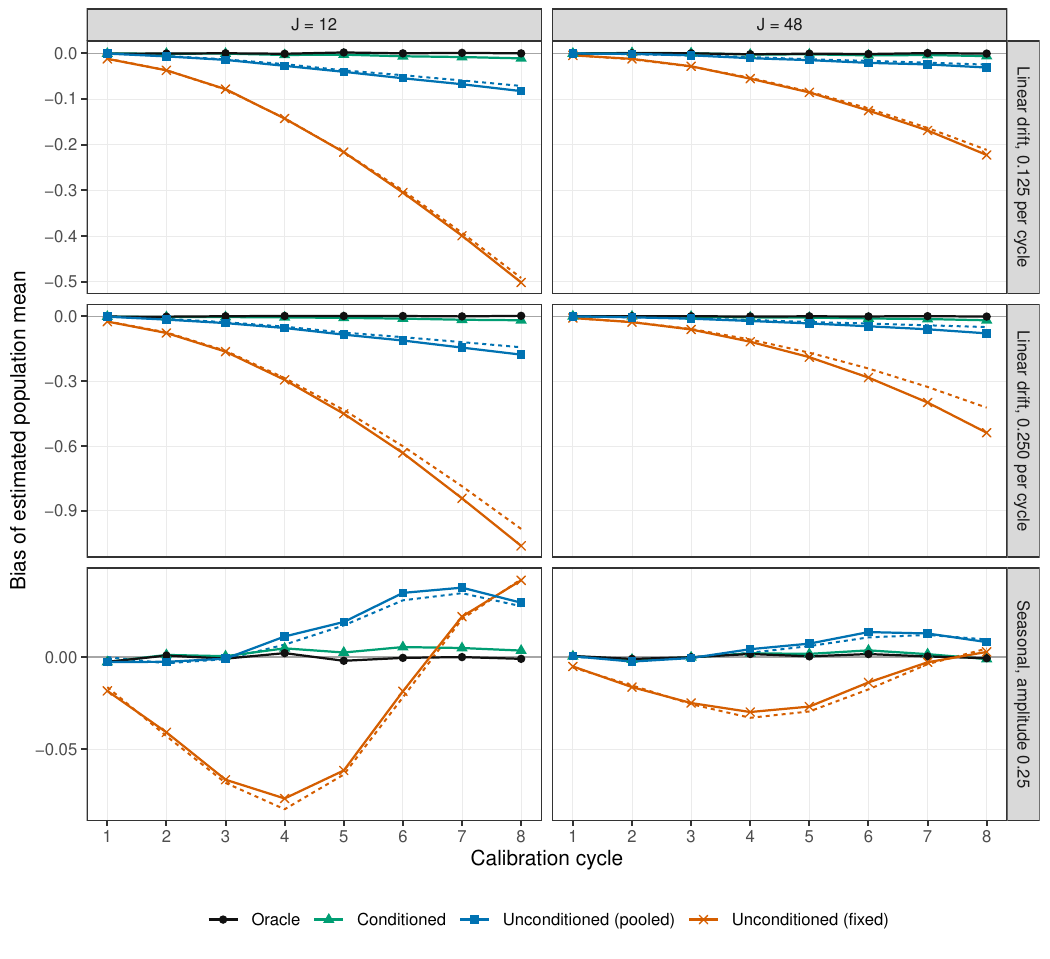}
\par\medskip
\raggedright
\small \textit{Note.} $N_g = 2{,}000$ and $\pi = .25$. Monte Carlo standard errors are at most $0.005$. Dashed lines show predictions from the recursion \eqref{eq:recursion} for the fixed-prior approach and from \eqref{eq:recursionpooled} for the pooled approach, evaluated at each cell's realized marginal anchor reliability.
\end{figure}

\section{Evaluation Under the Operational Proficiency Trajectory}

This section asks how large the bias is under the population change of an operational program. The evaluation is also a simulation, but its true proficiencies were taken from the reported scores of the Duolingo English Test, so the population's seasonal cycle, trend, and year-to-year shifts were those observed in practice. Item responses were generated from known parameters, so the missing data arose solely from the launch design. The evaluation quantifies the bias that a given calibration practice would produce under realistic population change and is not an estimate of drift in the operational scale of the Duolingo English Test.

\subsection{Data and Proficiency Definition}

The data were the reported scores of all certified sessions of the Duolingo English Test from January 2023 through June 2026. Each session contributed its timestamp $t_j$ and its overall score, which is reported in five-point increments on a 10--160 scale with a standard error of measurement of 4.36 points in the most recent reliability analysis \parencite{naismith2026}. Proficiency was defined by a rank-based inverse-normal transformation. Scores were jittered uniformly over their rounding intervals, ranks were converted to normal scores $\Phi^{-1}\{(r_j - 3/8)/(N + 1/4)\}$, and the result was standardized to the 2023 calendar year. Item responses were then generated under the model \eqref{eq:2pl} with known item parameters.

\subsection{The Proficiency Trajectory}

The top panel of Figure~\ref{fig:empirical} shows the trajectory. The day-level mean of $\theta$ followed a stable annual cycle with a December peak and an amplitude of approximately $0.14$, together with a trend of $0.02$ per year. Annual means were elevated by $0.09$ in 2024 and $0.07$ in 2025 and returned to the 2023 level in 2026.

\subsection{Design}

The design followed that of the controlled simulation, with monthly launches and quarterly calibrations. The pool held $J \in \{12, 48\}$ items, all of which were administered to every sampled session. At the start of each of the 42 months, the $r = J/12$ oldest items were retired and $r$ new items were launched, so the pool turned over annually. Quarterly calibrations at months $3, 6, \dots, 42$ estimated the parameters of the three cohorts launched in each window, which had been administered for three, two, and one month, respectively. Launches therefore occurred within calibration windows. Fixed item parameter calibration, the distribution of true item parameters, and the initialization of the operational pool were as in the controlled simulation. Realized marginal anchor reliabilities were $.63$ for $J = 12$ and $.87$ for $J = 48$. Each month contributed $N_g = 10{,}000$ sessions sampled without replacement, and there were 100 replications.

\subsection{Calibration Approaches and Outcomes}

The four calibration approaches were defined as in the controlled simulation. The fixed-prior unconditioned approach held $\theta \sim \normal(0,1)$. The pooled unconditioned approach estimated one population per quarterly window, so that each window contained two launches. The conditioned approach placed block boundaries at every launch, which with monthly launches produced monthly blocks. The oracle approach used the true parameters.

As in the controlled simulation, the primary outcome was the estimated population mean. For each month and approach, we fixed the item parameters at the values produced by that approach and estimated the month's population mean by MML from the month's responses to previously calibrated items. We report the difference between this estimate and the estimate obtained from the same responses under the oracle calibration. Because both estimates use the same simulated responses, the difference removes sampling error that is common to all approaches and isolates the error due to calibration. We also report the difficulty bias of each launched cohort, relative to the conditioned approach.

Theoretical predictions for the two unconditioned approaches were computed from the information-weighted forms of \eqref{eq:recursion} and \eqref{eq:recursionpooled}, adapted to windows that contain several launches. For the fixed-prior approach, the unmodeled shift for each cohort is the mean of the monthly population means over the cohort's exposure. For the pooled approach, it is the difference between that mean and the window average. Predictions were evaluated on the realized monthly means at the realized marginal anchor reliabilities. The prediction for the conditioned approach is zero.

\subsection{Results}

\begin{figure}[htbp]
\caption{Population Trajectory and Calibration Performance in the Simulation Under the Operational Proficiency Trajectory}
\label{fig:empirical}
\centering
\includegraphics[width=0.78\textwidth]{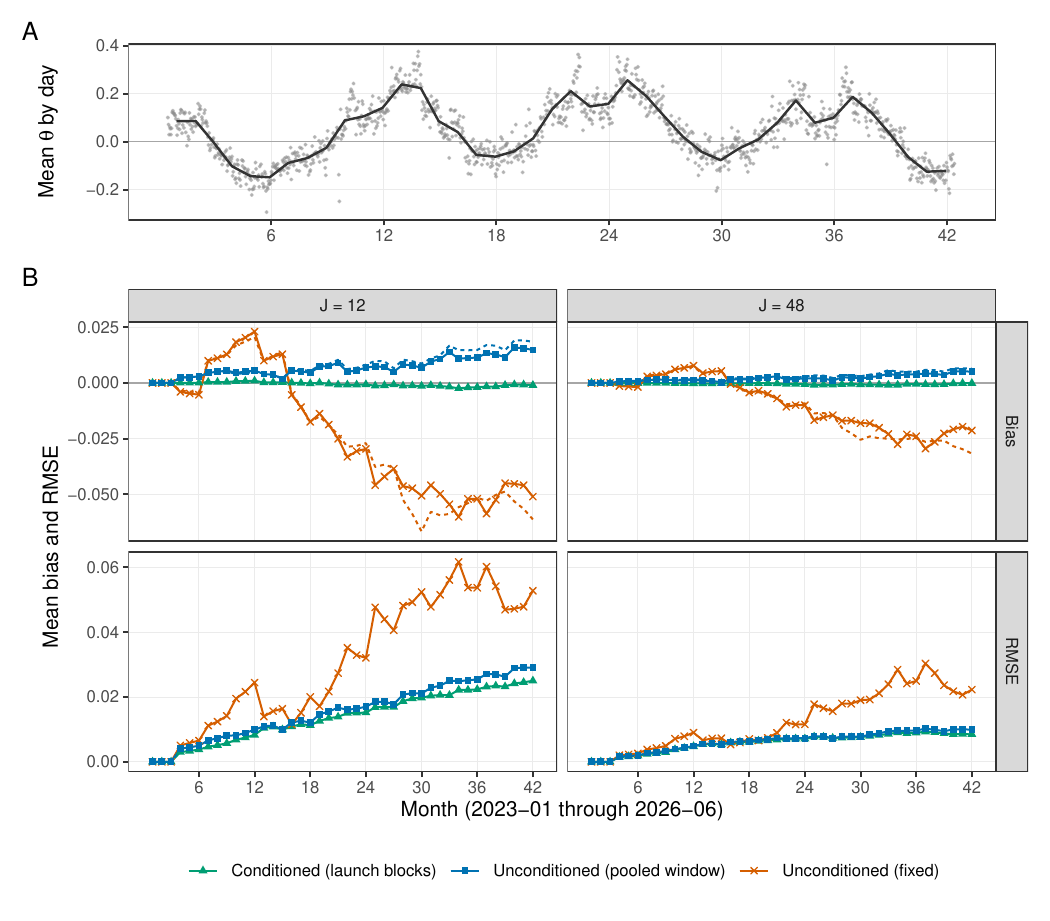}
\par\medskip
\raggedright
\small \textit{Note.} Top: day-level mean of $\theta$ (points) with monthly means (line). Bottom: bias and root mean squared error of the estimated monthly mean under each approach's parameters, relative to the oracle calibration. Monte Carlo standard errors are at most $0.003$. Dashed lines in the bias panels show predictions from the recursion \eqref{eq:recursion} for the two unconditioned approaches, evaluated on the realized monthly means at the realized marginal anchor reliabilities. The oracle series is identically zero by construction and is omitted.
\end{figure}

The recursion closely approximated the bias trajectories of both unconditioned approaches (Figure~\ref{fig:empirical}). Mean absolute deviations between observed and predicted bias were at most $0.002$ through month~30, and the final-year mean bias of the fixed-prior approach was within $0.004$ of the prediction ($-0.051$ observed vs.\ $-0.055$ predicted for $J = 12$; $-0.023$ vs.\ $-0.026$ for $J = 48$).

The seasonal and slower components of the population path affected the scale differently. Each cohort's difficulty bias carried the seasonal component according to its launch month, with opposite signs for cohorts launched near the seasonal peak and trough. Because the pool contained cohorts launched in every month of the preceding year, these contributions largely offset one another when averaged over the pool. Individual cohorts therefore retained a seasonal bias, but the reported scale reflected mainly the slower changes in the population. The elevated means of 2024 and 2025 were reflected in the item parameters, and the corresponding score bias persisted after the population mean had returned to its 2023 level.

Under the pooled approach, the difficulty bias of launched cohorts increased as their exposure within the window decreased. Relative to the conditioned approach, cohorts with three, two, and one months of exposure were biased by $0.010$, $0.014$, and $0.015$, respectively, for $J = 12$ and by $0.003$, $0.005$, and $0.005$ for $J = 48$. This ordering is consistent with Proposition~\ref{prop:bias}: the shorter an item's exposure, the larger the difference between the population mean during its exposure and the window average. This within-window bias is in addition to the slower accumulation that affects all cohorts under the pooled approach. Under the conditioned approach, cohort biases were within $0.002$ of zero and showed no systematic ordering.

The second row of Figure~\ref{fig:empirical} shows RMSE. RMSE increased over the calibration history for every approach that estimated the population, consistent with estimation error in fixed anchors carrying into newly calibrated items \parencite{jewsburynydick2026} and accumulating as those items become anchors for later launches. In the final year, RMSE for the conditioned approach was $0.023$ for $J = 12$ and $0.009$ for $J = 48$, and RMSE for the pooled approach was slightly higher. RMSE for the fixed-prior approach diverged from the others as its bias came to dominate, reaching $0.053$ and $0.024$.

\section{Discussion}

When item availability depends on calendar time, launch-induced missingness is ignorable for calibration models that condition on time but not for models that omit it. A launched item's difficulty is then biased by $(1 - \rhoA)\delta$, and under repeated launches with fixed anchors the bias accumulates until changes in the population mean are reflected entirely in the item parameters, at a rate that anchor reliability and the refresh rate do not affect. Both simulations supported these results. The recursions of Proposition~\ref{prop:accumulation} and \eqref{eq:recursionpooled} reproduced the final-cycle bias of the unconditioned approaches to within $0.02$ under moderate drift and seasonal change in the controlled simulation, and to within $0.004$ under the operational trajectory, although they understated the bias under steep drift. Under the pooled approach, cohorts with shorter exposure had larger bias, as the exposure-weighted shift of Proposition~\ref{prop:bias} implies. Placing block boundaries at launches removed the systematic bias in both evaluations, at a variance cost consistent with Remark~\ref{rem:cost}.

These results extend established theory to continuous testing. That conditioning on the variable that drives the missingness removes the bias is an instance of the result for covariate-dependent missingness \parencite{little1995}, of the requirement that each design group's ability distribution be correctly specified \parencite{eggenverhelst2011}, and of findings that ignorability fails in adaptive designs when the analysis omits information on which the design depended \parencite{wang2020subscale,liu2025catmissing}. The bias of a single launch is a special case of the difficulty bias that \textcite{demars2002incomplete} found when incomplete data from groups of different ability are calibrated by marginal maximum likelihood under a single population. It is also the familiar consequence of a prior that is not updated in fixed item parameter calibration \parencite{kim2006,keller2013sustainability}, and its proportionality to the shift parallels the growth of equating bias with group differences \parencite{powers2014groupdifferences}. In testing programs that administer forms in batches, the requirement is met by the common-item nonequivalent-groups design, in which the population of each administration is estimated separately \parencite{kolenbrennan2014,hansonbeguin2002,vondavier2019pisa}. Batch testing thus places a block boundary at each administration. Continuous testing does not, and unless the calibration design adds them, repeated launches turn the bias of each launch into scale drift.

Background covariates can also adjust for nonequivalent groups in linking and equating \parencite{haberman2015pseudo,wallin2019kernel,pokropek2020pseudo,wallin2023propensity,laukaityte2026propensity}, particularly when anchors are short and groups differ in ability \parencite{albano2019covariates}. In the present setting, such covariates reduce bias in the same way as higher anchor reliability in Proposition~\ref{prop:bias}, by locating each examinee's proficiency more precisely, but unless they include test date they do not make the missingness ignorable. Linking error in trend estimation is usually treated as a random component that adds to the standard errors of trends \parencite{robitzsch2019linking}, standard errors of the linking functions themselves can be derived \parencite{barrett2019linking}, and general methods to estimate it are available, including for common-population linking \parencite{jewsbury2025commonpop}. The error studied here is instead systematic, and fixed-parameter approaches are known to bias trend estimates under other violations of their assumptions \parencite{sachse2016trends}.

The practical importance of the bias depends on the program, but it should not be judged by the bias of a single launch: under a sustained trend, it accumulates over cycles until the scale absorbs the trend, as the numerical example following Proposition~\ref{prop:accumulation} illustrates. The bias is also larger when the anchor set is weak and when a launch coincides with a rapid change in examinee composition. Because the pseudo-true parameters reproduce the conditional distribution of the launched-item responses exactly in the linear-factor model, the bias cannot be detected by item or model fit statistics such as the RMSD \parencite{kohler2020rmsd}, and the power of such statistics is limited for items located far from the population \parencite{joo2024invariance}. By Remark~\ref{rem:cost}, conditioning reduces mean squared error when the anticipated shift exceeds the standard error of a block mean, about $0.01$ at the monthly volumes considered here. With small blocks and a stable population, the variance cost can exceed the bias removed, as in the null condition of the controlled simulation.

Several limitations should be noted. The bias results are exact only in the linear-factor model. Under the two-parameter logistic model, the approximation understated the bias, and discrimination estimates were biased upward, when the population moved far from the anchors' difficulty range. Both simulations used linear forms, so conclusions for adaptive designs rest on Proposition~\ref{prop:ignorable} rather than on direct evaluation. The operational-trajectory evaluation simulated item responses and did not reproduce adaptive selection, exposure control, or item parameter drift. In addition, because proficiency was standardized using reported scores, which include measurement error, the trajectory understates changes in the population mean in true-proficiency units by a factor of approximately the square root of score reliability, so the reported biases are conservative. The analysis assumes that anchor parameters are invariant (Assumption~\ref{ass:anchor}). Anchor drift is a separate source of error. Finally, when launches are frequent, block-wise conditioning may be impractical. The latent regression model introduced in the Setup, with a basis $f(t)$ such as a trend and annual harmonics, is then a more parsimonious alternative, and models in which the latent distribution depends on continuous covariates are available \parencite{vondavier2010stochastic,bauer2017mnlfa,andersson2021laplace}, as are models with smooth or monotone time trends in latent traits \parencite{liu2020monotone}. The latent regression model is also covered by Proposition~\ref{prop:ignorable}, but if $f$ is misspecified, the residual shift during a launched item's exposure plays the role of $\delta$ in Proposition~\ref{prop:bias}.

Subject to these limitations, our results support placing block boundaries at every launch as a routine part of calibration in continuous testing programs. The cost is two parameters per block, estimated from anchor responses already collected. For programs that already update the latent distribution in fixed item parameter calibration, the only change is to end calibration windows at launches. Without conditioning, reported score trends then understate real change in proficiency, and cut scores gradually come to correspond to different levels of proficiency.

\printbibliography

\appendix
\renewcommand{\theHequation}{A\arabic{equation}}

\section{Proofs}

\subsection*{Proof of Proposition~\ref{prop:ignorable}}

The joint density of the observed data and the missingness pattern, given arrival time, is
\begin{align}
f(y_{\obs,j}, m_j \mid t_j; \xi, \eta, \phi)
  &= \int \Pr(m_j \mid y_j, t_j; \phi)\, f(y_j \mid t_j; \xi, \eta) \dd y_{\mathrm{mis},j} \notag \\
  &= \Pr(m_j \mid y_{\obs,j}, t_j; \phi)\, f(y_{\obs,j} \mid t_j; \xi, \eta) ,
\end{align}
where the second equality uses \eqref{eq:selection} to move the selection probability outside the integral over the missing responses. For adaptive selection the same factorization holds by the sequential argument of \textcite{mislevywu1996}. Because $\phi$ is distinct from $(\xi, \eta)$, the selection factor does not depend on $(\xi, \eta)$, so likelihood-based and Bayesian inference based on $\prod_j f(y_{\obs,j} \mid t_j; \xi, \eta)$ coincides with inference based on the joint model. The condition used is missingness at random for the realized pattern at the realized observed values. \qed

\subsection*{Proof of Proposition~\ref{prop:nonignorable}}

Write the marginal mechanism as in \eqref{eq:marginalmech}. By (i), there exist times $t_0 < t_1$ in $\mathcal{T}$ and a pattern $m$ with $\Pr(m \mid y_{\obs}, t_0) \neq \Pr(m \mid y_{\obs}, t_1)$ on a set of positive probability. For a launch at interior time $\tau_L$, for example, any pattern that includes the launched item has probability zero before $\tau_L$ and positive probability after it. By (ii), the joint density of $(\theta, t)$ does not factor, so $p(t \mid \theta)$ varies with $\theta$. Because the missing responses have nondegenerate item response functions, they are informative about $\theta$, so $p(t \mid y_j)$ varies with $y_{\mathrm{mis},j}$ on a set of positive probability. The integral in \eqref{eq:marginalmech} therefore depends on $y_{\mathrm{mis},j}$, the observed-data factorization of \textcite{rubin1976} fails for the marginal model, and the mechanism is not ignorable for that model. As a consequence, under standard regularity conditions (a compact parameter space, a dominated and continuous log-likelihood, and a uniquely identified projection), the unconditioned estimator converges to the Kullback--Leibler projection of the true observed-data distribution onto the marginal model \parencite{white1982}. Proposition~\ref{prop:bias} computes this projection for a launched item in the linear-factor model and shows that it differs from the true values when $\delta \neq 0$ and $\rhoA < 1$. \qed

\subsection*{Proof of Proposition~\ref{prop:bias}}

Work in the linear-factor model of Setting L. The anchor score
\begin{equation*}
x \;=\; I_\Anc^{-1} \sum_{i \in \Anc} a_i \left( y_i + a_i b_i \right) \;=\; \theta + \varepsilon, \qquad \varepsilon \sim \normal(0, v), \quad v = I_\Anc^{-1}, \quad I_\Anc = \sum_{i \in \Anc} a_i^2 ,
\end{equation*}
is sufficient for $\theta$ among the anchor responses.

\emph{Reduction.} The anchors' factor of the model likelihood contains no free parameters, so as $N \to \infty$ the unconditioned estimator $(\hat{a}_n, \hat{b}_n)$ converges to the maximizer $(\alpha^\ast, \beta^\ast)$ of $\E_{\mathrm{true}} \log f_{\mathrm{mod}}(y_n \mid x; \alpha, \beta)$, or equivalently to the minimizer of the expected Kullback--Leibler divergence $\E_x\, \mathrm{KL}\{ f_{\mathrm{true}}(y_n \mid x) \,\|\, f_{\mathrm{mod}}(y_n \mid x; \alpha, \beta) \}$.

\emph{Conditional distributions.} Under the true model, $\theta \sim \normal(\delta, 1)$ and $\theta \mid x \sim \normal(\delta + \rhoA (x - \delta),\, 1 - \rhoA)$, so
\begin{equation*}
y_n \mid x \;\sim\; \normal\!\big( a_n \left[ \rhoA x + (1 - \rhoA)\delta - b_n \right],\; 1 + a_n^2 (1 - \rhoA) \big) .
\end{equation*}
Under the analysis model, $\theta \sim \normal(0, 1)$ and $\theta \mid x \sim \normal(\rhoA x,\, 1 - \rhoA)$, so
\begin{equation*}
y_n \mid x \;\sim\; \normal\!\big( \alpha \left[ \rhoA x - \beta \right],\; 1 + \alpha^2 (1 - \rhoA) \big) .
\end{equation*}

\emph{Matching.} Setting $\alpha = a_n$ and $\beta = b_n - (1 - \rhoA)\delta$ makes the two conditional distributions identical for every $x$, so the expected divergence equals zero. Distinct $(\alpha, \beta)$ with $\alpha > 0$ induce distinct conditional distributions, so the minimizer is unique. This proves \eqref{eq:biasb}. Because the divergence at the pseudo-true values is zero, the misspecified model reproduces the conditional distribution of the launched item's responses exactly.

\emph{Scoring.} Maximum likelihood scoring with plug-in difficulties $\tilde{b}_i = b_i - \Delta_i$ on a test with information $I = \sum_i a_i^2$ gives $\hat{\theta} = I^{-1} \sum_i a_i ( y_i + a_i \tilde{b}_i ) = \theta + I^{-1} \sum_i a_i e_i - \sum_i w_i \Delta_i$ with $w_i = a_i^2 / I$. Hence $\E[\hat{\theta} - \theta] = -\sum_i w_i \Delta_i = -\wlau (1 - \rhoA) \delta$ when $\Delta_i = (1 - \rhoA)\delta$ for launched items and zero for anchors, which proves \eqref{eq:biastheta}. Bayesian scoring shrinks deviations from the prior mean by the test reliability but contains the same parameter-offset term to first order.

\emph{Scope.} The derivation assumes a homogeneous exposure window, with $\theta \sim \normal(\delta, 1)$ throughout. If $\mu(t)$ varies within the window, the true distribution of $y_n$ given $x$ is a mixture over exposure times. A first-order expansion of the projection around the homogeneous case replaces $\delta$ by the exposure-weighted mean $\int \mu(t) \dd F_n(t)$, where $F_n$ is the distribution of item $n$'s exposure times. The within-window dispersion of $\mu$ enters at second order. For the logistic model, the linear-factor model is the approximation in which each item contributes its Fisher information as a Gaussian measurement. Because the anchor information varies over $\theta$, averaging the shrinkage over the assumed population motivates using the marginal anchor reliability as $\rhoA$. \qed

\subsection*{Proof of Proposition~\ref{prop:accumulation}}

\emph{Recursion.} At cycle $g$, the anchor slots have plug-in difficulties $\tilde{b}_i = b_i - B_{k(i)}$, so the anchor score computed from them is $x = \theta - \bar{B}^{\Anc}_g + \varepsilon$ with $\varepsilon \sim \normal(0, v)$. Under the fixed assumed prior $\normal(0, 1)$, the mean ability attributed to examinees given the anchors is $\rhoA\, \E[x] = \rhoA ( g\delta - \bar{B}^{\Anc}_g )$. By the matching argument in the proof of Proposition~\ref{prop:bias}, the launched slot's difficulty is biased by the remainder of the shift: $B_g = g\delta - \rhoA ( g\delta - \bar{B}^{\Anc}_g )$, which is \eqref{eq:recursion}. The expression for the score bias follows from the scoring expansion with $\Delta_i = B_{k(i)}$ across the $K$ pool slots.

\emph{Steady state.} Substituting $B^{p}_g = g\delta + c_0$ into \eqref{eq:recursion}, and using the fact that the anchor slots at cycle $g$ are cohorts $g - 1, \dots, g - K + 1$ with mean index $g - K/2$, gives $c_0 (1 - \rhoA) = -\rhoA K \delta / 2$, that is, $c_0 = -\rhoA K \delta / \{ 2 (1 - \rhoA) \}$. Deviations $h_g = B_g - B^{p}_g$ satisfy $h_g = \rhoA \cdot \mathrm{mean}( h_{g-1}, \dots, h_{g-K+1} )$, with characteristic equation $z^{K-1} = \tfrac{\rhoA}{K-1} \sum_{j=0}^{K-2} z^j$. For $|z| \ge 1$ the right side has modulus at most $\rhoA |z|^{K-2} < |z|^{K-1}$, so every root lies strictly inside the unit circle and $B_g = g\delta + c_0 + O(\lambda^g)$ with $\lambda < 1$. For $K = 2$ the deviation recursion is $h_g = \rhoA h_{g-1}$, so $\lambda = \rhoA$. Averaging over the pool gives $S_g = -\delta ( g - \tfrac{K-1}{2} ) - c_0 + O(\lambda^g)$, so $S_g - S_{g-1} \to -\delta$. During the first $K - 1$ cycles, the original calibration occupies several slots with zero bias, so $\bar{B}^{\Anc}_g$ averages over fewer distinct cohorts. This affects only the initial conditions, which are covered by the transient bound. With unequal information weights, \eqref{eq:recursion} holds with $\bar{B}^{\Anc}_g$ and $S_g$ information-weighted. The modulus bound applies unchanged because the weights sum to one, and $c_0$ generalizes with $K/2$ replaced by the information-weighted mean anchor lag. The steady-state rate $-\delta$ is unchanged. \qed

\clearpage
\begin{center}
\textbf{Supplementary Material}
\end{center}
\renewcommand{\thetable}{S\arabic{table}}
\setcounter{table}{0}
\renewcommand{\theHtable}{S\arabic{table}}

\begin{table}[htbp]
\caption{Final-Cycle Bias and RMSE of the Estimated Population Mean in the Controlled Simulation}
\label{tab:study1}
\centering
\footnotesize
\linespread{1}\selectfont
\setlength{\tabcolsep}{3pt}
\begin{tabular}{lrrrcrrrrrr}
\toprule
 & & & & & \multicolumn{2}{c}{Conditioned} & \multicolumn{2}{c}{Pooled} & \multicolumn{2}{c}{Fixed prior} \\
\cmidrule(lr){6-7} \cmidrule(lr){8-9} \cmidrule(lr){10-11}
Path & $N_g$ & $J$ & $\pi$ & $\bar{\rho}_{\Anc}$ & Bias & RMSE & Bias (pred.) & RMSE & Bias (pred.) & RMSE \\
\midrule
None & 500 & 12 & .25 & .63 & 0.000 & 0.102 & 0.000 (0.000) & 0.095 & 0.000 (0.000) & 0.070 \\
None & 500 & 12 & .50 & .53 & 0.004 & 0.161 & 0.002 (0.000) & 0.127 & 0.000 (0.000) & 0.063 \\
None & 500 & 48 & .25 & .87 & $-$0.005 & 0.064 & $-$0.005 (0.000) & 0.063 & $-$0.004 (0.000) & 0.058 \\
None & 500 & 48 & .50 & .82 & $-$0.002 & 0.089 & $-$0.002 (0.000) & 0.084 & $-$0.002 (0.000) & 0.063 \\
None & 2{,}000 & 12 & .25 & .63 & $-$0.002 & 0.052 & $-$0.001 (0.000) & 0.048 & 0.000 (0.000) & 0.034 \\
None & 2{,}000 & 12 & .50 & .53 & $-$0.004 & 0.085 & $-$0.003 (0.000) & 0.068 & $-$0.002 (0.000) & 0.033 \\
None & 2{,}000 & 48 & .25 & .87 & 0.001 & 0.032 & 0.001 (0.000) & 0.031 & 0.001 (0.000) & 0.029 \\
None & 2{,}000 & 48 & .50 & .82 & 0.002 & 0.045 & 0.001 (0.000) & 0.042 & 0.001 (0.000) & 0.030 \\
\addlinespace
Drift $.125$ & 500 & 12 & .25 & .63 & $-$0.024 & 0.135 & $-$0.091 ($-$0.071) & 0.149 & $-$0.497 ($-$0.491) & 0.503 \\
Drift $.125$ & 500 & 12 & .50 & .53 & $-$0.054 & 0.233 & $-$0.225 ($-$0.190) & 0.275 & $-$0.805 ($-$0.797) & 0.808 \\
Drift $.125$ & 500 & 48 & .25 & .87 & $-$0.024 & 0.074 & $-$0.047 ($-$0.025) & 0.082 & $-$0.228 ($-$0.212) & 0.235 \\
Drift $.125$ & 500 & 48 & .50 & .82 & $-$0.052 & 0.116 & $-$0.115 ($-$0.074) & 0.147 & $-$0.506 ($-$0.499) & 0.509 \\
Drift $.125$ & 2{,}000 & 12 & .25 & .63 & $-$0.011 & 0.075 & $-$0.083 ($-$0.071) & 0.105 & $-$0.502 ($-$0.492) & 0.504 \\
Drift $.125$ & 2{,}000 & 12 & .50 & .53 & $-$0.003 & 0.108 & $-$0.197 ($-$0.190) & 0.211 & $-$0.802 ($-$0.796) & 0.802 \\
Drift $.125$ & 2{,}000 & 48 & .25 & .87 & $-$0.006 & 0.040 & $-$0.031 ($-$0.025) & 0.049 & $-$0.223 ($-$0.211) & 0.225 \\
Drift $.125$ & 2{,}000 & 48 & .50 & .82 & $-$0.017 & 0.059 & $-$0.090 ($-$0.074) & 0.103 & $-$0.509 ($-$0.499) & 0.510 \\
\addlinespace
Drift $.250$ & 500 & 12 & .25 & .63 & $-$0.045 & 0.224 & $-$0.196 ($-$0.143) & 0.266 & $-$1.066 ($-$0.984) & 1.072 \\
Drift $.250$ & 500 & 12 & .50 & .53 & $-$0.106 & 0.392 & $-$0.488 ($-$0.380) & 0.537 & $-$1.654 ($-$1.593) & 1.656 \\
Drift $.250$ & 500 & 48 & .25 & .87 & $-$0.058 & 0.116 & $-$0.114 ($-$0.050) & 0.148 & $-$0.553 ($-$0.423) & 0.557 \\
Drift $.250$ & 500 & 48 & .50 & .82 & $-$0.123 & 0.196 & $-$0.272 ($-$0.147) & 0.300 & $-$1.118 ($-$0.998) & 1.119 \\
Drift $.250$ & 2{,}000 & 12 & .25 & .63 & $-$0.018 & 0.109 & $-$0.177 ($-$0.143) & 0.198 & $-$1.062 ($-$0.983) & 1.065 \\
Drift $.250$ & 2{,}000 & 12 & .50 & .53 & $-$0.028 & 0.189 & $-$0.450 ($-$0.380) & 0.462 & $-$1.652 ($-$1.593) & 1.653 \\
Drift $.250$ & 2{,}000 & 48 & .25 & .87 & $-$0.018 & 0.051 & $-$0.079 ($-$0.050) & 0.090 & $-$0.539 ($-$0.422) & 0.540 \\
Drift $.250$ & 2{,}000 & 48 & .50 & .82 & $-$0.027 & 0.082 & $-$0.201 ($-$0.147) & 0.211 & $-$1.110 ($-$0.998) & 1.111 \\
\addlinespace
Seasonal & 500 & 12 & .25 & .63 & 0.005 & 0.106 & 0.032 (0.027) & 0.104 & 0.042 (0.042) & 0.083 \\
Seasonal & 500 & 12 & .50 & .53 & $-$0.002 & 0.165 & 0.052 (0.062) & 0.144 & 0.113 (0.119) & 0.131 \\
Seasonal & 500 & 48 & .25 & .87 & 0.003 & 0.062 & 0.012 (0.010) & 0.062 & 0.007 (0.005) & 0.057 \\
Seasonal & 500 & 48 & .50 & .82 & $-$0.001 & 0.086 & 0.022 (0.024) & 0.084 & 0.037 (0.045) & 0.071 \\
Seasonal & 2{,}000 & 12 & .25 & .63 & 0.004 & 0.051 & 0.029 (0.028) & 0.056 & 0.042 (0.042) & 0.056 \\
Seasonal & 2{,}000 & 12 & .50 & .53 & 0.000 & 0.092 & 0.057 (0.062) & 0.092 & 0.116 (0.119) & 0.122 \\
Seasonal & 2{,}000 & 48 & .25 & .87 & $-$0.001 & 0.033 & 0.008 (0.010) & 0.033 & 0.003 (0.005) & 0.030 \\
Seasonal & 2{,}000 & 48 & .50 & .82 & $-$0.002 & 0.045 & 0.021 (0.024) & 0.047 & 0.041 (0.045) & 0.051 \\
\bottomrule
\end{tabular}
\par\medskip
\raggedright
\small \textit{Note.} Values are for cycle $g = 8$ over 500 replications. $\bar{\rho}_{\Anc}$ is the realized final-cycle marginal anchor reliability. Predictions are from Equation~\eqref{eq:recursion} for the fixed-prior approach and from Equation~\eqref{eq:recursionpooled} for the pooled approach. The prediction for the conditioned approach is zero. The oracle approach had absolute bias at most $0.005$ and RMSE between $0.023$ and $0.067$ in every cell.
\end{table}

\end{document}